\documentclass[10pt,a4paper]{article}

\usepackage[utf8]{inputenc}
\usepackage[T1]{fontenc}
\usepackage[english]{babel}
\usepackage{amsmath,amsthm}
\usepackage{newtxtext,newtxmath}
\usepackage[margin=1.8cm]{geometry}
\usepackage{microtype}
\usepackage{booktabs}
\usepackage[font=small,skip=3pt]{caption}
\usepackage{multicol}
\usepackage[round]{natbib}
\usepackage{xcolor}
\usepackage{tikz}
\usepackage{pgfplots}
\usepackage{hyperref}
\usepackage{cleveref}

\pgfplotsset{compat=1.16}
\usetikzlibrary{arrows.meta,positioning,calc,patterns}
\usepgfplotslibrary{groupplots,fillbetween}

\definecolor{cInk}{HTML}{1A1A1A}
\definecolor{cGold}{HTML}{B8860B}
\definecolor{cGoldPale}{HTML}{F5EBD3}
\definecolor{cMute}{HTML}{8A8A8A}

\hypersetup{colorlinks=true,linkcolor=cGold!70!black,citecolor=cGold!70!black,urlcolor=cGold!70!black}
\newcommand{\doi}[1]{\href{https://doi.org/#1}{\nolinkurl{doi:#1}}}
\newtheorem{theorem}{Theorem}
\newtheorem{proposition}{Proposition}
\theoremstyle{definition}
\newtheorem{definition}{Definition}
\newtheorem{assumption}{Assumption}
\crefname{assumption}{Assumption}{Assumptions}
\Crefname{assumption}{Assumption}{Assumptions}
\crefname{definition}{Definition}{Definitions}
\Crefname{definition}{Definition}{Definitions}

\newcommand{\R}{\mathbb{R}}
\newcommand{\D}{\mathcal{D}}
\DeclareMathOperator*{\argmax}{arg\,max}

\newcommand{\numAllowHalf}{2.29}
\newcommand{\numCareAuto}{0.5}

\newcommand{\numCareLabor}{23}
\newcommand{\numChargeEight}{29}

\newcommand{\numChargeOverMeanHalf}{13}
\newcommand{\numChargeOverShareHalf}{44}
\newcommand{\numConcNothing}{45}

\newcommand{\numCountries}{218}
\newcommand{\numCoveredFull}{64}
\newcommand{\numCoveredHalf}{47}

\newcommand{\numDetHighThree}{99}
\newcommand{\numDetLowThree}{49}

\newcommand{\numEnviousHalf}{10}

\newcommand{\numEpisodeLow}{2.0}

\newcommand{\numFailRate}{5}

\newcommand{\numFloorMeanLow}{20}

\newcommand{\numFloorWorstLow}{2}

\newcommand{\numFrontierCases}{500}

\newcommand{\numFrontierNone}{176}
\newcommand{\numFrontierNoneMixed}{151}

\newcommand{\numGrievEight}{2}
\newcommand{\numGrievHalf}{13}
\newcommand{\numGrievLow}{35}

\newcommand{\numJurorsHigh}{2}
\newcommand{\numJurorsLow}{14}
\newcommand{\numLowCurrent}{1.33}
\newcommand{\numLowGfHalf}{0.66}

\newcommand{\numMinGfHalf}{0.02}
\newcommand{\numMotive}{10}
\newcommand{\numMotiveEight}{0}
\newcommand{\numMotiveHalf}{85}
\newcommand{\numMotiveLow}{100}
\newcommand{\numNothingLow}{0.9}
\newcommand{\numOutOne}{5}
\newcommand{\numOutTwentyEight}{0.26}
\newcommand{\numOutTwentyFull}{64}
\newcommand{\numOutTwentyNine}{7.5}

\newcommand{\numProcClosed}{77}

\newcommand{\numProcOpenFive}{96}
\newcommand{\numProcOpenTen}{99.8}
\newcommand{\numProcQuarterTwenty}{99.4}
\newcommand{\numRatioMax}{0.26}
\newcommand{\numRefTests}{30}
\newcommand{\numRobotShare}{30}

\newcommand{\numRoundsLowMax}{2429}
\newcommand{\numRoundsLowMedian}{535}
\newcommand{\numSellers}{64}

\newcommand{\numShortBuyers}{51}
\newcommand{\numShortHalf}{25}
\newcommand{\numShortQuarter}{13}
\newcommand{\numShortSellers}{0}
\newcommand{\numShortThreeQ}{41}

\newcommand{\numSold}{39}
\newcommand{\numTests}{57}
\newcommand{\numThresholdEight}{1.09}
\newcommand{\numTradedLow}{30}
\newcommand{\numWedgeFive}{34}
\newcommand{\numWedgeTen}{75}
\newcommand{\numWorldMean}{4.58}

\title{\vspace{-1.5cm}Abundance through Automation: Robots, AI,\\ and Universal Desired Resources for a Society of Care}
\author{Eduardo C. Garrido-Merch\'an\\
\small Universidad Pontificia Comillas, Instituto de Investigaci\'on Tecnol\'ogica (IIT), Madrid\\
\small \texttt{ecgarrido@comillas.edu}}
\date{\small November 2026}

\begin{document}
\maketitle
\vspace{-0.9cm}

\begin{abstract}
\noindent Artificial intelligence and robotics make the automation of most human labor in production a concrete prospect, and a person whose only asset is such labor then has no claim on what machines produce. We design an institution for that economy from its technology. Production is carried out by cells, groups of robots run by an artificial steward, which have no owner and are bound by a public charter. A cell reproduces itself at cost, covers in full what illness or disability requires, and pays the rest to all persons as an equal and unconditional dividend. It keeps within an ecological budget, coordinates with other cells without a center, and opens its records to juries drawn by lot. We prove that a cell sustains itself without surplus, that the dividend makes a floor of goods, subsistence and education included, affordable at every price whether or not a person works, and that every equilibrium is efficient. Scarcity ends exactly when all desired bundles fit within the budget, and the motive for conflict over goods is bounded by the value of scarcity. Cells find prices at a known rate from footprint demands alone, pooled reserve keeps service through failures and covers care, and juries detect falsified records at a rate set by the civic competence of the population. Experiments on closed forms, synthetic economies and national emissions data measure each guarantee.
\end{abstract}

{\raggedleft\footnotesize
``[A]ll accumulated capital being social property, no one can be its exclusive proprietor.''\\
P.-J. Proudhon, \emph{What is Property?} (1840; trans.\ B.~R. Tucker)\\[3pt]
``The machine is the symbol of human liberty, the sign of our domination over nature,\\
the attribute of our power, the expression of our right, the emblem of our personality.''\\
P.-J. Proudhon, \emph{System of Economical Contradictions} (1846; trans.\ B.~R. Tucker)\par}

\section{Introduction}
\label{sec:intro}

Machines are taking over the tasks that people are paid for. \citet{frey2017future} classify about 47 percent of United States employment as highly susceptible to computerisation. \citet{eloundou2024gpts} estimate that large language models with software built on them could affect more than half of the tasks in just over 46 percent of jobs, and \citet{acemoglu2020robots} measure lower employment and wages where industrial robots spread. Production is also changing place: fab labs put digital fabrication within reach of a neighbourhood \citep{gershenfeld2005fab}, a printer makes 48 percent of its own parts by count, fasteners aside \citep{jones2011reprap}, and cities are instrumented with sensors and digital coordination \citep{batty2012smart}.

A market economy gives a person access to goods through the sale of labor and the ownership of property. Full automation closes the first channel for labor in production: when a robot performs every productive task, such labor commands no price, and a person who owns nothing else can buy nothing, however plentiful goods are. \citet{brynjolfsson2022turing} warns that automation that substitutes for labor concentrates income and power in those who control the machines, and \citet{korinek2019artificial} show that displaced workers generally lose unless they are compensated. Output is also bounded physically, since human activity has to stay within planetary boundaries \citep{rockstrom2009safe}. The institutions in use were designed for economies of human labor. How production by machines should be governed, and how its product should reach every person, has no formal answer.

The answers on offer decide who owns the machines. A planner who directs them gives up the knowledge that prices carry and that no central body can assemble \citep{hayek1945use}. Private holders concentrate the income of an economy that needs no workers, and transfers financed from that income make every person depend on a continuing act of redistribution. All three keep a premise of the age of labor, that productive equipment needs an owner to run it and to collect its product. Machines that schedule, repair and rebuild themselves remove the first half of that premise. An institution built on what remains has to meet several demands at once. It has to pay every person an income, respect the limits of nature, leave persons free to work, tell them the truth about what the machines do, keep them secure, and treat them justly.

We propose that the machines govern themselves under a charter that persons write. The robots of a neighbourhood, with the software that runs them, form a unit that belongs to no one. The unit covers its own upkeep and replacement, and pays everything beyond that to all persons in equal shares, as an income that nobody has to earn. What a person needs because she is ill or disabled is covered in full before the shares are counted. It stays within an ecological budget, agrees prices with other units by exchanging a few numbers, with no center, and keeps public records that juries of persons drawn by lot can audit. Persons receive the income, remain free to work, to care, to teach and to build, and decide the limits within which the machines operate. We call Universal Desired Resources the state in which every person obtains the goods she desires.

The paper makes five contributions. The first is the institution itself, a charter of five clauses with a formal model of the economy it governs. The second is a set of guarantees on income, namely self-sustaining units and a floor of goods at every price, and the third is a theory of scarcity and peace. The fourth is a set of guarantees on self-governance, namely coordination without a center, service through failures and oversight by juries, and the fifth is an experimental measurement of every guarantee.

\Cref{sec:related} reviews the literatures on which the design draws, \Cref{sec:model} builds the model, \Cref{sec:theory} proves the guarantees, \Cref{sec:experiments} reports the experiments, and \Cref{sec:conclusion} concludes with limitations and future work.

\section{Related Work}
\label{sec:related}

The introduction set out a design problem, and three literatures supply its parts: the economics of scarcity and ecological limits, self-governing organizations and algorithms, and care and civic oversight.

\citet{menger1871grundsatze} distinguishes economic goods, whose available quantity falls short of requirements, from non-economic goods, and observes that a good passes from one class to the other as quantities change. \citet{hayek1945use} locates the function of prices in the communication of knowledge of particular circumstances of time and place. \citet{coase1960problem} shows that bargaining at zero transaction cost reaches an efficient use of a resource whatever the assignment of rights, and \citet{weitzman1974prices} compares control by prices and by quantities under uncertainty. The price adjustment that we analyse is t\^atonnement, which \citet{cheung2020tatonnement} study as a gradient method. \citet{daly1992allocation} separates the scale of resource use, set collectively, from its distribution and its allocation by markets, and \citet{singer2002one} argues for equal per-capita shares of the atmosphere with trading. These proposals divide one sink among persons in an economy of human labor. In our design the equal share is the form in which machines without an owner pay out their whole net product, and designs circulate as a global commons with local manufacture, as \citet{kostakis2015design} describe.

\citet{vostrom1961organization} call \emph{polycentric} an order with many formally independent centers of decision. \citet{hassan2021decentralized} define a decentralized autonomous organization as a blockchain-based system in which people coordinate and govern themselves through self-executing rules. \citet{nedic2009distributed} study agents that minimize a sum of convex functions while exchanging information only with neighbours, and \citet{zheng2022ai} train a social planner and economic agents by two-level deep reinforcement learning. We give the self-executing rules to the machines that produce, and leave no planner. \citet{held2006ethics} argues that care is a relation between persons; our model counts hours of care and leaves the relation outside it. \citet{flanigan2021fair} develop algorithms that select panels of randomly chosen constituents for citizens' assemblies. Against this background, the contribution is a charter under which the machines of a fully automated economy govern themselves, with proofs of what it guarantees to persons. \Cref{sec:model} builds the economy that the charter governs.

\section{The Model}
\label{sec:model}

The literatures above supply prices, budgets, protocols and juries, and none assembles them into an institution for production without labor. This section does. We state the intuition first, then define the technology, the cell and its charter, preferences and equilibrium, and close with the definition of the goal.

Under full automation a model of exchange must say what reaches a person whose endowment was labor. When robots make both goods and robots, machines can be multiplied at will, and the inputs that cannot are the capacity of ecological sinks and the time of persons. A good is then a quantity of sink capacity in useful form. Whoever governs the machines decides how sink capacity becomes goods and for whom. An owner is one possible governor. A set of public rules that the machines execute, and that names every person as beneficiary, is another, and it is the one we model. We call a \emph{sink} any natural system whose regeneration bounds a flow of use, whether it absorbs a waste or renews a resource.

Time is divided into periods. There are $N$ persons, each resident in one of $M$ \emph{nodes}; a node is a smart city or district with \emph{fab labs}, workshops of digitally controlled machines. The robots of a node, together with the software that schedules, maintains and replaces them, form its \emph{cell}, and we call that software the \emph{steward} of the cell. The set $\D$ of goods and services that robots produce has $n$ elements, and person $i$ consumes a \emph{request profile} $r_i\in\R^n_+$ per period. Sinks have $B$ dimensions and regenerate a fixed capacity $Z\in\R^B_{++}$ per period, of which the \emph{ecological budget} $E\in\R^B_{++}$ is the part beyond basic needs, as \Cref{as:pref} specifies. The first assumption fixes the technology, and it carries the paper's premise about automation.

\begin{assumption}[Full automation with open designs]
\label{as:auto}
A robot serves for $\ell$ periods and supplies one robot-period of work in each. Building a robot takes $\tau<\ell$ robot-periods and a direct footprint $\phi_R\in\R^B_+$. A unit of good $g$ takes $a_g\ge0$ robot-periods and a direct footprint $\Phi^0_g\in\R^B_+$, and draws on at least one sink. Production uses no human labor and no other input. Every person and every cell is free to build, rent and operate robots.
\end{assumption}

Every result below is conditional on this strong form of automation. It excludes inputs that are neither replicable nor regenerating, such as ore and urban land, and its last clause is institutional: designs are open, so entry into every line of production is free. We collect the requirements of a good in the \emph{life-cycle footprint} matrix $\Phi\in\R^{B\times n}_+$ with columns
\begin{equation}
\Phi_g=\Phi^0_g+\frac{a_g}{\ell-\tau}\,\phi_R ,
\label{eq:lifecycle}
\end{equation}
and write $\phi(r)=\Phi r$ for the footprint of a request profile $r$. The second term charges good $g$ with its share of the robots worn out in making it, and \Cref{prop:rent} shows that $\phi(r)$ is the sink capacity that $r$ draws. Machines that can run themselves still need rules on what they owe and to whom, which the next definition supplies.

\begin{definition}[Charter]
\label{def:charter}
A cell has no owner and is bound by five clauses. (C1) Reproduction: the cell delivers goods at cost, with no margin, replaces its robots as they retire and keeps a reserve of capacity. (C2) Dividend: in every period each living person receives a \emph{dividend} of $E/N$ capacity \emph{credits}; credits are transferable within their period, and the claim that generates them is inalienable and independent of work. (C3) Limit: whoever draws a footprint cancels credits of equal amount, so that no more than $E$ is drawn. (C4) Protocol: cells agree the prices of credits among themselves by exchanging footprint totals and prices. (C5) Oversight: every record of a cell is public, juries of persons drawn by lot audit it, and persons set $E$ and amend the charter.
\end{definition}

The first clause is self-management: a cell needs no owner to keep producing, and \Cref{prop:rent} shows that at cost it neither accumulates nor runs down. The second is the normative premise of the design: the dignity of every person constrains what machines are for, and once needs are met their whole net product is owed to all persons equally. The claim is inalienable, so a person can transfer this period's credits and cannot sell or pledge future ones, which keeps the claim alive whatever she has chosen or suffered. A newborn receives it at birth, and nobody loses it by working or by declining to work. The third clause makes the ecological budget a rule about quantities, and the fourth leaves coordination to the cells. The fifth keeps the last word with persons: the machines manage the means, and persons set the limits and verify that they are kept. Any person or body can found a cell by placing robots under the charter, and a cell can found others, since robots build robots.

\begin{assumption}[Preferences and the dignity bundle]
\label{as:pref}
Person $i$ needs a \emph{dignity bundle} $\sigma_i=\sigma+\eta_i$ per period: $\sigma\in\R^n_+$ covers subsistence and education, and $\eta_i\in\R^n_+$ what her illness or disability requires. In every dimension $Z>\sum_i\phi(\sigma_i)$. Requests, desires and the budget are measured above the bundles: $r_i$ is consumption beyond $\sigma_i$, and $E=Z-\sum_i\phi(\sigma_i)$ is the rest. Person $i$ ranks pairs $(r_i,t_i)$ by $u_i(r_i)+t_i$, where $t_i\ge0$ is her holding of a \emph{numéraire}, the good in which prices are quoted, of which she is endowed with $T_i\ge0$. Each $u_i:\R^n_+\to\R$ is continuous and $\mu$-strongly concave for a common $\mu>0$: $u_i(\alpha r+(1-\alpha)r')\ge\alpha u_i(r)+(1-\alpha)u_i(r')+\tfrac{\mu}{2}\alpha(1-\alpha)\lVert r-r'\rVert^2$ for all $r,r'$ and $\alpha\in[0,1]$, with $\lVert\cdot\rVert$ the Euclidean norm.
\end{assumption}

That capacity exceeds the bundles is a condition of sufficiency on technology; where it fails, no institution lets everyone subsist. Every person receives, and never trades, the credits that cover $\sigma_i$. Education belongs to $\sigma$ because \Cref{prop:oversight} makes oversight depend on it, and health to $\sigma_i$ because every person desires it, so its cost is met under scarcity as in abundance. With mean need $\bar\eta=\tfrac1N\sum_j\eta_j$, linearity of $\phi$ gives $E/N=Z/N-\phi(\sigma)-\phi(\bar\eta)$. One person's need lowers every dividend, hers included, by $\phi(\eta_i)/N$: all share the cost of an illness in equal parts, with no contract to stay out of. Her cell records a need and juries audit it under clause C5, except that the cell publishes the total alone and opens a record only to its jury. The numéraire stands for what persons do for one another: care, teaching, craft, research and any other work they choose. Its leading instance is human time, so $T_i$ is the time of person $i$ that others are willing to pay for, and a person unable to work has $T_i=0$. Nothing in the charter conditions the dividend on $T_i$ or on its use, which is how the model states the freedom to work. Strong concavity makes wants for automated goods satiable: $u_i$ has a unique maximizer $d_i=\argmax_{r\ge0}u_i(r)$, the \emph{desired bundle} of person $i$, while wants for the numéraire remain unbounded. Satiable wants admit a state in which nothing automated is scarce.

\begin{definition}[Abundance]
\label{def:abundance}
The economy is \emph{abundant} if all desired bundles fit within the ecological budget, $\sum_{i=1}^N\phi(d_i)\le E$.
\end{definition}

Prices are quoted in numéraire. Credits trade at $\lambda\in\R^B_+$ per unit, and cells deliver goods at $p=\Phi^{\top}\lambda$, their cost in credits, which \Cref{prop:rent} justifies. The \emph{budget set} of person $i$ is $\mathcal{B}_i(\lambda)=\{(r,t)\in\R^n_+\times\R_+:\lambda\cdot\phi(r)+t\le\lambda\cdot E/N+T_i\}$: what she spends on goods and keeps in numéraire cannot exceed the value of her dividend and of her time.

\begin{definition}[Equilibrium]
\label{def:eq}
Prices $\lambda^\star\in\R^B_+$ and choices $(r^\star_i,t^\star_i)_i$ form an \emph{equilibrium} if each $(r^\star_i,t^\star_i)$ maximizes $u_i(r)+t$ over $\mathcal{B}_i(\lambda^\star)$, if $\sum_i\phi(r^\star_i)\le E$, and if $\lambda^\star\cdot\big(E-\sum_i\phi(r^\star_i)\big)=0$.
\end{definition}

Every person chooses her best affordable request, credits cancelled do not exceed those issued, and a credit in excess supply is free. Several results need to exclude persons unable to pay for the credits they would like to buy.

\begin{assumption}[Ample numéraire]
\label{as:liq}
For every person $i$, $T_i\ge u_i(d_i)-u_i(0)$.
\end{assumption}

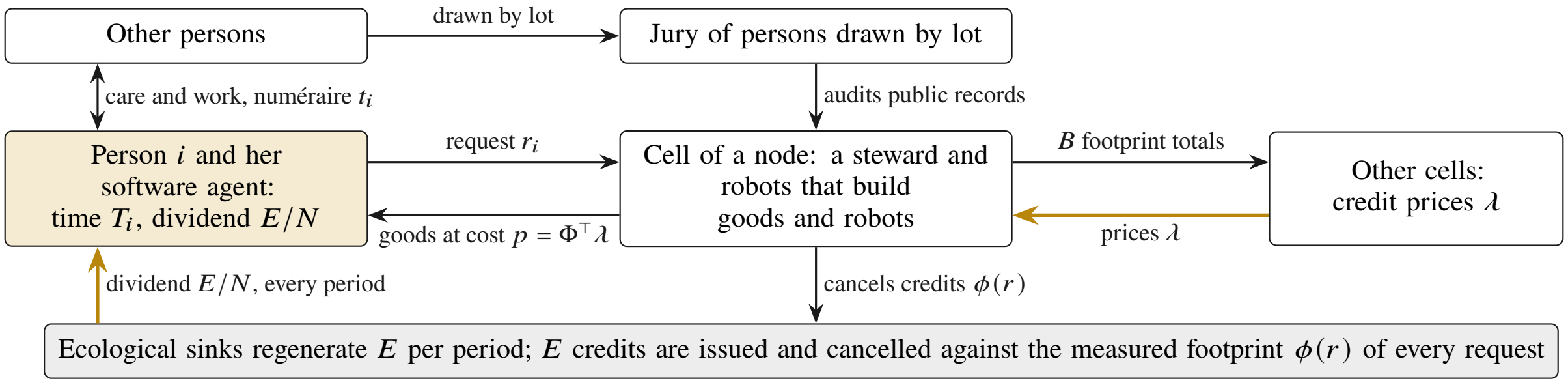
\begin{figure}[!ht]
\centering
\begin{tikzpicture}[>=Stealth, font=\footnotesize,
  box/.style={draw=cInk, rounded corners=2pt, align=center, inner sep=4pt, minimum height=1.15cm},
  lab/.style={font=\scriptsize, text=cInk, align=center, inner sep=2pt},
  flow/.style={->, cInk, line width=0.6pt},
  gflow/.style={->, cGold, line width=1pt}]
  \node[box, fill=cGoldPale, text width=3.4cm] (person) at (0,0) {Person $i$ and her software agent:\\ time $T_i$, dividend $E/N$};
  \node[box, text width=3.7cm] (node) at (6.4,0) {Cell of a node: a steward and\\ robots that build goods and robots};
  \node[box, text width=2.7cm] (market) at (12.5,0) {Other cells:\\ credit prices $\lambda$};
  \node[box, fill=cMute!15, text width=15.1cm, minimum height=0.55cm] (sinks) at (6.25,-1.65) {Ecological sinks regenerate $E$ per period; $E$ credits are issued and cancelled against the measured footprint $\phi(r)$ of every request};
  \node[box, text width=3.4cm, minimum height=0.55cm] (others) at (0,1.55) {Other persons};
  \node[box, text width=3.7cm, minimum height=0.55cm] (jury) at (6.4,1.55) {Jury of persons drawn by lot};
  \draw[gflow] ($(sinks.north -| person.south)+(-0.9,0)$) -- node[lab, right] {dividend $E/N$, every period} ($(person.south)+(-0.9,0)$);
  \draw[flow] ($(person.east)+(0,0.27)$) -- node[lab, above] {request $r_i$} ($(node.west)+(0,0.27)$);
  \draw[flow] ($(node.west)+(0,-0.27)$) -- node[lab, below] {goods at cost $p=\Phi^{\top}\lambda$} ($(person.east)+(0,-0.27)$);
  \draw[flow] ($(node.east)+(0,0.27)$) -- node[lab, above] {$B$ footprint totals} ($(market.west)+(0,0.27)$);
  \draw[gflow] ($(market.west)+(0,-0.27)$) -- node[lab, below] {prices $\lambda$} ($(node.east)+(0,-0.27)$);
  \draw[flow] (node.south) -- node[lab, right] {cancels credits $\phi(r)$} (node.south |- sinks.north);
  \draw[flow, <->] ($(person.north)+(-0.9,0)$) -- node[lab, right] {care and work, numéraire $t_i$} ($(others.south)+(-0.9,0)$);
  \draw[flow] (others.east) -- node[lab, above] {drawn by lot} (jury.west);
  \draw[flow] (jury.south) -- node[lab, right] {audits public records} (node.north);
\end{tikzpicture}
\caption{The model. Each person holds her time and an equal dividend of capacity credits. The cell of her node turns requests into goods delivered at their life-cycle footprint, and agrees prices with the other cells by exchanging footprint totals. Juries of persons audit the records of the cell.}
\label{fig:arch}
\end{figure}

The bound is the most that person $i$ would ever pay for goods: by optimality against $r=0$, her best reply to any $\lambda$ costs at most $u_i(d_i)-u_i(0)$. Under \Cref{as:liq} the constraint $t_i\ge0$ never binds and choices maximize $u_i(r)-\lambda\cdot\phi(r)$. The assumption describes an economy in which human time remains a valued asset for everyone, and it fails for whoever cannot work; \Cref{thm:floor} and parts of \Cref{thm:eq} do without it. We say that \emph{Universal Desired Resources} holds when $r_i=d_i$ for every person $i$. \Cref{fig:arch} assembles the model, and \Cref{sec:theory} establishes what it guarantees.

\section{Guarantees}
\label{sec:theory}

This section proves what the charter delivers, clause by clause. We show that a cell sustains itself at cost, establish the floor, and characterize equilibrium and the motive for conflict. We then bound the cost of coordination among cells, note that the budget is a hard cap, size the reserve that keeps cells and care in service, and close with oversight.

Clause C1 asks a cell to deliver at cost. Two doubts arise: whether a cell that takes no margin covers its own replacement, and whether a private holder of robots beside it still collects the income of the economy. Free replication settles both in the long run. The statement concerns a stationary state in which prices repeat and entry has removed profit and loss. We call \emph{scarcity rent} any return to an asset beyond interest on its cost of reproduction.

\begin{proposition}[A cell sustains itself at cost]
\label{prop:rent}
Let \Cref{as:auto} hold, let $\iota\ge0$ be a given rate of interest per period, and suppose $A=\sum_{s=1}^{\ell}(1+\iota)^{-s}>\tau$. Consider a stationary state in which every activity is in use and none yields a profit or a loss, with credit prices $\lambda\in\R^B_+$, a rental $v$ per robot-period and a robot price $P$. Payments fall due at the opening of each period. Then
\begin{equation}
v=\frac{\lambda\cdot\phi_R}{A-\tau},\qquad P=Av,\qquad p_g=\lambda\cdot\Big(\Phi^0_g+\frac{a_g}{A-\tau}\,\phi_R\Big),
\label{eq:rent}
\end{equation}
and whoever holds a robot earns the rate $\iota$ on $P$ and nothing more. At $\iota=0$ prices are $p=\Phi^{\top}\lambda$, and a stationary economy without idle robots that delivers $r$ per period draws the footprint $\phi(r)$.
\end{proposition}

\begin{proof}
A robot bought today earns $v$ in each of the next $\ell$ periods, which is worth $Av$ today. Indifference between owning and renting gives $P=Av$, and an asset that pays $v$ for $\ell$ periods and costs $Av$ yields exactly $\iota$. Building a robot costs $\tau v+\lambda\cdot\phi_R$, and free entry equates this cost to $P$; hence $(A-\tau)v=\lambda\cdot\phi_R$. Zero profit on good $g$ gives $p_g=a_gv+\lambda\cdot\Phi^0_g$. At $\iota=0$, $A=\ell$ and $p_g=\lambda\cdot\Phi_g$ by \eqref{eq:lifecycle}. Let $y$ robots be built per period, so that $\ell y$ are in service. Robot time balances when $\ell y=a\cdot r+\tau y$, that is $y=a\cdot r/(\ell-\tau)$, and the footprint drawn is $\Phi^0r+y\,\phi_R=\Phi r$.
\end{proof}

By \eqref{eq:rent} a robot is worth the credits embodied in it plus interest, and nothing when credits are free. A cell that delivers at $p=\Phi^{\top}\lambda$ therefore covers the replacement of its robots exactly and holds no surplus to distribute or to defend. Private holders of robots can operate beside the cells; under free entry they earn the rate $\iota$ and no more, so the charter takes nothing from them. With positive interest goods cost more than their physical footprint: for $\ell=10$ and $\tau=1$ the charge for embodied robots rises by \numWedgeFive{} percent at five percent interest and by \numWedgeTen{} percent at ten. Before the stationary state robots are scarce and earn a rent, whose duration replication limits where credits permit. In the stationary state the income from goods beyond interest is the value of the credits, and clause C2 pays it to persons.

A person with no valued work and no numéraire has the budget set $\mathcal{B}_i(\lambda)$ with $T_i=0$, and the floor is the part of it that survives every price of credits. The guarantee is uniform in $\lambda$: goods are assumed available at the stationary prices of \Cref{prop:rent}, and at a positive interest rate $\Phi$ stands for the priced matrix of \eqref{eq:rent}.

\begin{theorem}[A floor at every price]
\label{thm:floor}
Let \Cref{as:auto} hold with goods priced at $p=\Phi^{\top}\lambda$, and let $F=\{r\in\R^n_+:\phi(r)\le E/N\}$. (i) For every $\lambda\in\R^B_+$, every person $i$ and every $T_i\ge0$, $F\times\{T_i\}\subseteq\mathcal{B}_i(\lambda)$, and a request in $F$ requires no purchase of credits. (ii) If $r\notin F$, there is a $\lambda\in\R^B_+$ at which a person with $T_i=0$ cannot afford $r$. (iii) Let shares $\theta_1,\dots,\theta_N\in\R^B_+$ with $\sum_i\theta_i=E$ replace the equal dividend, and let $\underline\theta=\min_i\theta_i$ componentwise. The requests that every person can afford at every price without numéraire are those with $\phi(r)\le\underline\theta$. Moreover $\underline\theta\le E/N$, with equality if and only if $\theta_i=E/N$ for all $i$.
\end{theorem}

\begin{proof}
(i) If $r\in F$ and $\lambda\ge0$ then $\lambda\cdot\phi(r)\le\lambda\cdot E/N$, so $(r,T_i)\in\mathcal{B}_i(\lambda)$, and the credits that $r$ requires are within the person's own. (ii) If $\phi_b(r)>E_b/N$ for some boundary $b$, let $\lambda$ be the $b$-th unit vector; the cost $\phi_b(r)$ exceeds the income $E_b/N$. (iii) By parts (i) and (ii) applied to $\theta_i$, person $i$ can afford $r$ at every price without numéraire exactly when $\phi(r)\le\theta_i$. The intersection over $i$ is $\{\phi(r)\le\underline\theta\}$. For each $b$, $N\underline\theta_b\le\sum_i\theta_{ib}=E_b$, with equality only if every $\theta_{ib}$ equals $E_b/N$.
\end{proof}

Geometrically, every budget line turns around the point $E/N$, and $F$ is what all budget sets share. The floor does not depend on a person's capacity or wish to work, on benevolence, or on credits finding a buyer, since she can use her own dividend without trading. Part (i) holds for every $T_i$, so every hour that a person chooses to work adds its full reward to her budget. Part (iii) characterizes the equal dividend as the division under which the share guaranteed to everyone is largest. Parts (i) and (ii) also show why needs are covered before the dividend. Were the whole capacity divided in equal shares, a person without numéraire would meet her bundle at every price only if $\phi(\sigma_i)\le Z/N$. Under \Cref{as:pref} it suffices that the mean bundle fit within $Z/N$. The price is that needs have to be certified, where the dividend has only to count persons.

Exchange adds to the floor, and at some point scarcity ends. An allocation $(r,t)$ is feasible if $r_i\ge0$, $t_i\ge0$, $\sum_i\phi(r_i)\le E$ and $\sum_it_i\le\sum_iT_i$. It is \emph{Pareto efficient} if no feasible allocation makes one person better off and none worse off. It is \emph{envy-free in net trades} if no person $i$ prefers to her own a net trade $(r_j,\,t_j-T_j)$ that she can pay for, that is with $T_i+t_j-T_j\ge0$ \citep{schmeidler1972fair}. Let $W(E)=\max\{\sum_iu_i(r_i):r_i\ge0,\ \sum_i\phi(r_i)\le E\}$ be the largest sum of utilities from goods that the budget allows.

\begin{theorem}[Equilibrium with and without numéraire]
\label{thm:eq}
Let \Cref{as:auto,as:pref} hold. (i) Every equilibrium is Pareto efficient. (ii) Every equilibrium gives each person at least $\max_{r\in F}u_i(r)+T_i$ and is envy-free in net trades. (iii) The price $\lambda^\star=0$ supports an equilibrium if and only if the economy is abundant, and then $r^\star_i=d_i$ for all $i$, however the issue is divided. (iv) Under \Cref{as:liq} an equilibrium exists; its allocation of goods $r^\star$ is unique, attains $W(E)$ and is the same for every division of the issue. (v) Let $B=1$ and let $D_0=\sum_{i:T_i>0}\phi(d_i)+\sum_{i:T_i=0}\min\{\phi(d_i),E/N\}$. If the economy is not abundant, an equilibrium exists when $D_0>E$ and none exists when $D_0<E$.
\end{theorem}

\begin{proof}
(i) Suppose a feasible $(r',t')$ makes nobody worse off and somebody better off. Each $(r'_i,t'_i)$ costs at least $\lambda^\star\cdot E/N+T_i$, since a cheaper bundle that is as good leaves numéraire to add, against optimality, and it costs strictly more for the person who gains. Summing, $\lambda^\star\cdot\sum_i\phi(r'_i)+\sum_it'_i>\lambda^\star\cdot E+\sum_iT_i$, which contradicts feasibility. (ii) The bound follows from \Cref{thm:floor}(i). By her budget constraint the net trade of person $j$ costs at most $\lambda^\star\cdot E/N$. A person $i$ who can pay for it therefore finds $(r^\star_j,\,T_i+t^\star_j-T_j)$ in $\mathcal{B}_i(\lambda^\star)$, where her own choice is best. (iii) If the economy is abundant, $r_i=d_i$ and $t_i=T_i$ are optimal at $\lambda=0$ and feasible. Conversely, at $\lambda^\star=0$ every budget set contains all requests, so $r^\star_i=d_i$, and feasibility gives abundance. (iv) The program defining $W(E)$ has a continuous, strongly concave objective and a closed convex feasible set that contains a point with $\sum_i\phi(r_i)<E$. Its maximizer $r^\star$ is therefore unique and satisfies the first-order (Karush-Kuhn-Tucker) conditions with a multiplier $\lambda^\star\ge0$: each $r^\star_i$ maximizes $u_i(r)-\lambda^\star\cdot\phi(r)$, and complementary slackness holds. Under \Cref{as:liq} these are the conditions of \Cref{def:eq}, and conversely. The division of the issue does not enter the program. (v) For $\lambda>0$ a person's demand for footprint is, by concavity, the smaller of her unconstrained demand and $E/N+T_i/\lambda$. Both are continuous and non-increasing in $\lambda$, the first by the proof of \Cref{thm:discovery}, so aggregate demand $D(\lambda)$ is too. It tends to $D_0$ as $\lambda\to0$ and to zero as $\lambda\to\infty$, because spending on goods is bounded. If $D_0>E$, some $\lambda>0$ gives $D(\lambda)=E$. If $D_0<E$, every $\lambda>0$ leaves credits unsold at a positive price, and at $\lambda=0$ demand is $\sum_i\phi(d_i)>E$.
\end{proof}

\begin{figure}[!ht]
\centering
\begin{tikzpicture}
\begin{axis}[name=market, width=0.42\textwidth, height=3.6cm,
  xlabel={credits demanded (share of the issue $E$)}, ylabel={credit price (relative)},
  xmin=0, xmax=3.3, ymin=0, ymax=2.3, xtick={0,0.5,1,1.5,2}, label style={font=\footnotesize}, tick label style={font=\footnotesize},
  legend style={font=\scriptsize, draw=none, fill=none, legend cell align=left, at={(0.99,0.98)}, anchor=north east},
  title={\scriptsize (a) the price of credits}, title style={yshift=-4pt}]
  \addplot[cInk, line width=1pt] table[x=q_x050, y=price]{results/demand.dat};
  \addlegendentry{$x=0.5$, scarce}
  \addplot[cGold, line width=1pt] table[x=q_x100, y=price]{results/demand.dat};
  \addlegendentry{$x=1$, threshold}
  \addplot[cGold, line width=1pt, dashed] table[x=q_x125, y=price]{results/demand.dat};
  \addlegendentry{$x=1.25$, abundant}
  \draw[cMute, line width=0.8pt] (axis cs:1,0) -- (axis cs:1,2.3);
  \node[font=\scriptsize, text=cMute, rotate=90, anchor=south west] at (axis cs:1,1.3) {issue $E$};
  \fill[cInk] (axis cs:1,1) circle (2pt) node[anchor=west, font=\scriptsize, xshift=2pt, yshift=3pt] {$\lambda^\star>0$};
  \fill[cGold] (axis cs:1,0) circle (2pt);
  \fill[cGold] (axis cs:0.8,0) circle (2pt);
\end{axis}
\begin{scope}[shift={($(market.south east)+(1.6cm,-0.95cm)$)}, >=Stealth, font=\scriptsize]
  \node[font=\scriptsize] at (3.1,3.82) {(b) the cap when sensing is imperfect};
  \draw[<->, cInk, line width=0.5pt] (0,3.3) -- node[above] {true regenerative capacity $\bar E$} (6.2,3.3);
  \fill[cGoldPale] (0,2.45) rectangle (4.65,3.05);
  \fill[pattern=north east lines, pattern color=cMute] (4.65,2.45) rectangle (6.2,3.05);
  \draw[cInk, line width=0.5pt] (0,2.45) rectangle (6.2,3.05);
  \node at (2.3,2.75) {issued $E=(1-\delta)\bar E$};
  \node[fill=white, inner sep=1pt] at (5.42,2.75) {$\delta\bar E$};
  \draw[->, cInk, line width=0.6pt] (3.1,2.35) -- node[right] {narrower certified error: $\delta'<\delta$} (3.1,1.7);
  \fill[cGoldPale] (0,1.0) rectangle (4.65,1.6);
  \fill[cGold!70] (4.65,1.0) rectangle (5.6,1.6);
  \fill[pattern=north east lines, pattern color=cMute] (5.6,1.0) rectangle (6.2,1.6);
  \draw[cInk, line width=0.5pt] (0,1.0) rectangle (6.2,1.6);
  \node at (2.3,1.3) {issued $E'=(1-\delta')\bar E$};
  \draw[cGold!60!black, line width=0.6pt] (5.12,1.0) -- (5.12,0.62);
  \node[anchor=north, align=center] at (4.3,0.65) {newly certified $(\delta-\delta')\bar E$,\\ issued as dividend};
\end{scope}
\end{tikzpicture}
\caption{Mechanisms behind the equilibrium and the cap. (a) \Cref{thm:eq}(iii): aggregate demand for credits in a synthetic economy with one boundary, at three levels of the ecological efficiency $x$ defined in \Cref{sec:experiments}. The price is positive while demand at a zero price exceeds the issue, and zero from the abundance threshold onward. (b) The cap: credits are issued net of the certified sensing error $\delta$, so true footprint stays within $\bar E$, and a narrower error bound releases capacity.}
\label{fig:mech2}
\end{figure}
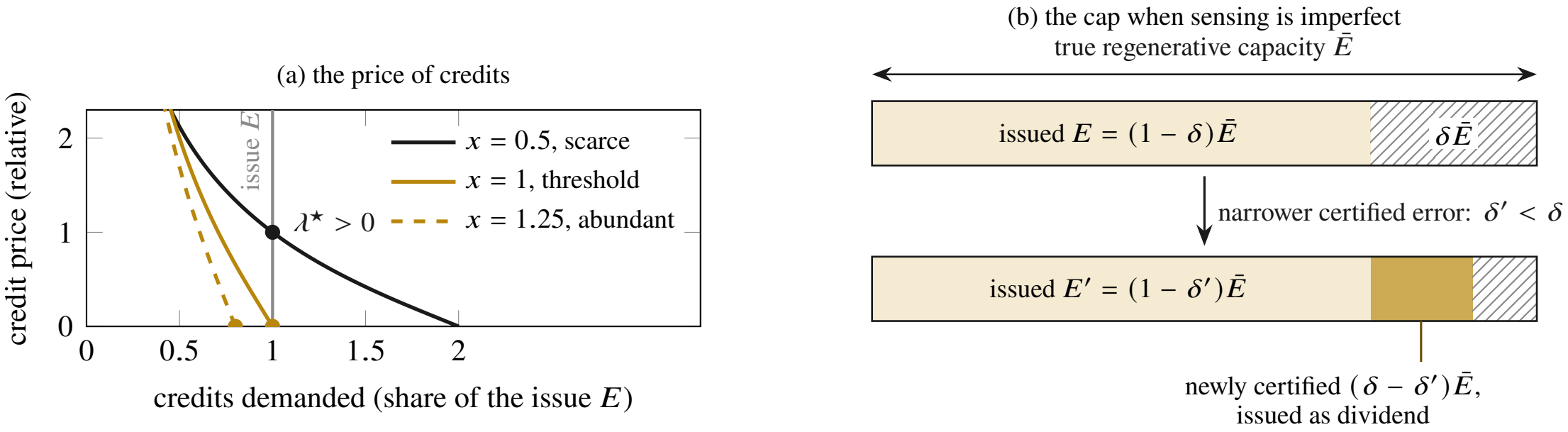

Part (i) settles the externalities that pass through a budgeted sink. Every use of a sink is charged its price $\lambda^\star$, and the charge reaches all persons in equal parts through the dividend, so whoever draws on a sink pays everyone else for the capacity she uses. Harm that passes through no sink is left to the juries of clause C5. Part (ii) is the justice of the equal dividend: nobody prefers a trade within her means. Part (iii) states Menger's passage from economic to non-economic goods, and \Cref{fig:mech2}(a) draws it. In an abundant economy credits are free and, by \eqref{eq:rent}, so are robots and every good in $\D$, and Universal Desired Resources holds under any division. The sum $W(E)$ of part (iv) is attained when every buyer can pay, and then the division decides who pays whom and leaves the allocation of goods unchanged, as in \citet{coase1960problem}. Part (v) marks a limit of prices. When the persons who hold numéraire want, at a vanishing price, less than the others would sell, no price clears: credits stay with persons who do not want them while persons who want them cannot pay. Gift is then the remaining channel.

Scarcity gives persons something to quarrel over. A person who takes goods by force or by fraud gains at most what separates her from her desired bundle, and whoever diverts credits gains at most their value. We call $G_i(r)=u_i(d_i)-u_i(r_i)$ the \emph{grievance} of person $i$ at an allocation $r$. The next result bounds both prizes in equilibrium by the value of scarcity.

\begin{proposition}[Scarcity bounds the motive for conflict]
\label{prop:peace}
Let \Cref{as:auto,as:pref,as:liq} hold and let $(\lambda^\star,r^\star)$ be an equilibrium. (i) For every person $i$, $0\le G_i(r^\star)\le\lambda^\star\cdot\big(\phi(d_i)-\phi(r^\star_i)\big)$. (ii) Total grievance is $\sum_iu_i(d_i)-W(E)$, it is at most $\lambda^\star\cdot\big(\sum_i\phi(d_i)-E\big)$, and it does not increase when the budget grows. (iii) The credits issued in a period are worth $\lambda^\star\cdot E$. (iv) All these quantities are zero if and only if the economy is abundant.
\end{proposition}

\begin{proof}
(i) Since $d_i$ maximizes $u_i$, $G_i\ge0$. Under \Cref{as:liq} the request $r^\star_i$ maximizes $u_i(r)-\lambda^\star\cdot\phi(r)$ over $r\ge0$, so $u_i(r^\star_i)-\lambda^\star\cdot\phi(r^\star_i)\ge u_i(d_i)-\lambda^\star\cdot\phi(d_i)$. (ii) By \Cref{thm:eq}(iv), $\sum_iu_i(r^\star_i)=W(E)$. Summing part (i) and using $\lambda^\star\cdot\sum_i\phi(r^\star_i)=\lambda^\star\cdot E$ from \Cref{def:eq} gives the bound, and $W$ is non-decreasing because a larger budget enlarges the feasible set. (iii) Each of the $E$ credits is worth its price. (iv) If the economy is abundant, $\lambda^\star=0$ and $r^\star_i=d_i$ by \Cref{thm:eq}(iii). Conversely, $G_i(r^\star)=0$ for all $i$ gives $r^\star_i=d_i$ by uniqueness of the maximizer, hence abundance by feasibility, and $\lambda^\star\cdot E=0$ gives $\lambda^\star=0$.
\end{proof}

A person who expects a sanction worth $s$ for taking goods has a motive only if $G_i>s$, and the sanction that leaves nobody with a motive is $\max_iG_i$. By part (i) it shrinks with the price of credits, and by part (iv) it is zero under abundance, where goods that anyone can have need no guard. Abundance is therefore sufficient for peace over automated goods, and short of it the security that the cells have to provide is measured by the value of scarcity. The equal and inalienable dividend removes a further prize, the division itself, since no share grows by lobbying. Quarrels over position or recognition lie outside the result.

\Cref{thm:eq} takes equilibrium prices as given, and clause C4 leaves the cells to find them. \citet{hayek1945use} holds that finding prices requires little knowledge from each participant, and the next theorem measures the communication needed by a rule that raises the price of a credit in excess demand and lowers it in excess supply. A round is a revision of bids before anything is cancelled. Write $r_i(\lambda)=\argmax_{r\ge0}[u_i(r)-\lambda\cdot\phi(r)]$ for the best reply of person $i$, $z(\lambda)=\sum_i\phi(r_i(\lambda))-E$ for excess demand, $q(\lambda)=\sum_i\max_{r\ge0}[u_i(r)-\lambda\cdot\phi(r)]+\lambda\cdot E$, and $\lVert\Phi\rVert_2$ for the largest singular value of $\Phi$.

\begin{theorem}[Coordination among cells]
\label{thm:discovery}
Let \Cref{as:auto,as:pref,as:liq} hold, let $L=N\lVert\Phi\rVert_2^2/\mu$, and let $\lambda^{k+1}=[\lambda^k+z(\lambda^k)/L]_+$ from any $\lambda^0\in\R^B_+$, where $[\cdot]_+$ is the componentwise positive part. For every equilibrium price $\lambda^\star$ and every $k\ge1$,
\begin{equation}
q(\lambda^k)-q(\lambda^\star)\le\frac{L\lVert\lambda^0-\lambda^\star\rVert^2}{2k}
\qquad\text{and}\qquad
\sum_{i=1}^N\lVert r_i(\lambda^k)-r^\star_i\rVert^2\le\frac{2}{\mu}\big(q(\lambda^k)-q(\lambda^\star)\big).
\label{eq:rate}
\end{equation}
In each round a person receives $B$ numbers and sends $B$ numbers.
\end{theorem}

\begin{proof}
Fix $\lambda,\lambda'$ and write $r=r_i(\lambda)$, $r'=r_i(\lambda')$. Strong concavity and the optimality of $r$ give $u_i(r)-\lambda\cdot\phi(r)\ge u_i(r')-\lambda\cdot\phi(r')+\tfrac{\mu}{2}\lVert r-r'\rVert^2$, and the same holds with the roles exchanged. Adding the two yields $(\lambda'-\lambda)\cdot(\phi(r)-\phi(r'))\ge\mu\lVert r-r'\rVert^2$, hence $\lVert r-r'\rVert\le\lVert\Phi\rVert_2\lVert\lambda-\lambda'\rVert/\mu$. Let $\psi_i(\lambda)=\max_{r\ge0}[u_i(r)-\lambda\cdot\phi(r)]$. Evaluating the objective of $\psi_i(\lambda')$ at $r$ and that of $\psi_i(\lambda)$ at $r'$ gives $0\le \psi_i(\lambda')-\psi_i(\lambda)+(\lambda'-\lambda)\cdot\phi(r)\le\lVert\Phi\rVert_2^2\lVert\lambda'-\lambda\rVert^2/\mu$. So $\psi_i$ is convex and differentiable with gradient $-\phi(r_i(\lambda))$, and $q$ is convex with $\nabla q=-z$, which is $L$-Lipschitz. Minimizers of $q$ over $\R^B_+$ satisfy $z\le0$ and $\lambda\cdot z=0$, which under \Cref{as:liq} are the conditions of \Cref{def:eq}. The iteration is a projected gradient step: $\lambda^{k+1}$ is the point of $\R^B_+$ nearest to $\lambda^k-\nabla q(\lambda^k)/L$, so $(\lambda^{k+1}-\lambda^k+\nabla q(\lambda^k)/L)\cdot(\lambda-\lambda^{k+1})\ge0$ for every $\lambda\ge0$. For such $\lambda$,
\begin{align}
q(\lambda^{k+1})&\le q(\lambda^k)+\nabla q(\lambda^k)\cdot(\lambda^{k+1}-\lambda^k)+\tfrac{L}{2}\lVert\lambda^{k+1}-\lambda^k\rVert^2 \nonumber\\
&\le q(\lambda)+\nabla q(\lambda^k)\cdot(\lambda^{k+1}-\lambda)+\tfrac{L}{2}\lVert\lambda^{k+1}-\lambda^k\rVert^2 \nonumber\\
&\le q(\lambda)+\tfrac{L}{2}\big(\lVert\lambda^k-\lambda\rVert^2-\lVert\lambda^{k+1}-\lambda\rVert^2\big),
\label{eq:descent}
\end{align}
by the Lipschitz gradient, by convexity, and by the projection inequality after expanding $\lVert\lambda^k-\lambda\rVert^2$ around $\lambda^{k+1}$. With $\lambda=\lambda^k$, \eqref{eq:descent} shows that $q(\lambda^k)$ decreases. With $\lambda=\lambda^\star$, summing over the first $k$ steps gives $k\,(q(\lambda^k)-q(\lambda^\star))\le\tfrac{L}{2}\lVert\lambda^0-\lambda^\star\rVert^2$. For the second bound let $\mathcal{L}(r,\lambda)=\sum_iu_i(r_i)-\lambda\cdot(\sum_i\phi(r_i)-E)$, which is $\mu$-strongly concave in $r$ and is maximized at $(r_i(\lambda))_i$ with value $q(\lambda)$. Then $\mathcal{L}(r^\star,\lambda)\le q(\lambda)-\tfrac{\mu}{2}\sum_i\lVert r_i(\lambda)-r^\star_i\rVert^2$, while $\mathcal{L}(r^\star,\lambda)\ge\sum_iu_i(r^\star_i)=q(\lambda^\star)$ because $\lambda\ge0$ and $r^\star$ is feasible.
\end{proof}

A person's agent hears $B$ prices and answers with the $B$ components of $\phi(r_i(\lambda))$, her cell forwards the sum over its residents, and her preferences stay with her. The update uses public totals and $L$ alone, so every cell can compute and check it. Nothing is cancelled before prices settle, so excess demand during the rounds draws on no sink. \Cref{sec:experiments} studies a variant in which no common price is posted and agents settle in pairs.

Clause C3 protects the budget against wrong prices and imperfect measurement by being a rule about quantities. Counting the dignity bundle in both, let $\bar E$ be the true regenerative capacity and $\delta\in[0,1)$ a certified bound on the share of any footprint that sensors miss, and let $E=(1-\delta)\bar E$ be issued. Cancelled credits equal measured footprint and total at most $E$, so true footprint is at most $E/(1-\delta)=\bar E$ at any prices, as \Cref{fig:mech2}(b) pictures. A charge on emissions has no such property, since its effect on quantity depends on its accuracy \citep{weitzman1974prices}. Let the bound tighten to $\delta'<\delta$ with measured footprints unchanged, so that $E'=(1-\delta')\bar E$ is issued, and let $\lambda$ and $\lambda'$ be equilibrium prices at $E$ and $E'$. Under \Cref{as:liq}, $\lambda'\cdot(E'-E)\le W(E')-W(E)\le\lambda\cdot(E'-E)$. The reason is that $W(E')$ is at most the value at budget $E'$ of the function $q$ evaluated at $\lambda$, which equals $W(E)+\lambda\cdot(E'-E)$, and symmetrically. This bounds what persons together would pay for audits that release capacity.

Two risks remain that prices do not insure: a cell can fail, and a person can need care that she cannot pay for. Both have one structure, in which the units that are able carry the load of those that are not, out of a reserve. Consider $m\ge2$ units. In each period a unit is \emph{down} independently with probability $\pi\in(0,1)$. A unit that is up has a reserve $H\ge0$, and a unit that is down leaves a load $h>0$ that the others carry in equal parts, up to their reserves. For care this is a contract signed before needs are known, and it lies outside the equilibrium model, where an hour of care is worth an hour to everyone.

\begin{proposition}[Pooled cover for cells and for care]
\label{prop:cover}
Let $K$ be the number of units down in a period and $\kappa=H/(H+h)$. (i) Every load is carried if and only if $K/m\le\kappa$, and if $\pi<\kappa$ this fails with probability at most $\pi(1-\pi)/\big(m(\kappa-\pi)^2\big)$. (ii) Let the units be cells that use the share $\rho\in(\tau/\ell,1]$ of their robot time. Then $\kappa=1-\rho$, and at zero interest the life-cycle footprint of good $g$ is $\Phi_g(\rho)=\Phi^0_g+a_g\phi_R/(\rho\ell-\tau)$. (iii) Let the units be persons with $H$ free hours, each in need with probability $\pi$ of $h$ hours of care that are worth $V$ hours to her. A member expects to give as many hours as she expects to receive, so joining raises her expected utility if and only if $V>h$, by at most $\pi(V-h)$ per period. (iv) If production required $w<H$ hours of labor per person, $\kappa$ would fall to $(H-w)/(H-w+h)$ for care.
\end{proposition}

\begin{proof}
(i) The $m-K$ units that are up hold $(m-K)H$ in reserve and $Kh$ is required, so every load is carried exactly when $Kh\le(m-K)H$, that is $K/m\le\kappa$. Since $K/m$ has mean $\pi$ and variance $\pi(1-\pi)/m$, Chebyshev's inequality bounds the probability that it exceeds $\kappa$. (ii) A cell of unit capacity carries the load $h=\rho$ and holds the reserve $H=1-\rho$. A stationary stock of $\ell y$ robots supplies $\rho\ell y$ robot-periods of use, which must equal $a\cdot r+\tau y$; hence $y=a\cdot r/(\rho\ell-\tau)$, and the footprint drawn is $\Phi^0r+y\,\phi_R$. (iii) In every period the hours given equal the hours received, and members are exchangeable, so each expects the fraction $1/m$ of both totals. An hour received is worth $V/h$ and an hour given costs one, which gives the sign, since hours change hands with positive probability; each total is at most $\pi mh$ in expectation. (iv) The map $H\mapsto H/(H+h)$ is increasing.
\end{proof}

\begin{figure}[!ht]
\centering
\begin{tikzpicture}
\begin{groupplot}[group style={group size=3 by 1, horizontal sep=1.45cm},
  width=0.335\textwidth, height=3.4cm,
  label style={font=\footnotesize}, tick label style={font=\footnotesize},
  legend style={font=\scriptsize, draw=none, fill=none, legend cell align=left},
  grid=major, grid style={cMute!25}]
\nextgroupplot[xmode=log, ymode=log, xmin=0.9, xmax=110, ymin=1e-8, ymax=3,
  xtick={1,2,5,10,20,50,100}, xticklabels={1,2,5,10,20,50,100},
  xlabel={number of cells $m$}, ylabel={probability of unserved load},
  title={\scriptsize (a) reserve pooled among cells}, title style={yshift=-4pt}, legend pos=south west]
  \addplot[cMute, line width=1pt, densely dotted, mark=*, mark size=1.2pt, mark options={solid}] table[x=M,y=u100]{results/resilience.dat};
  \addlegendentry{no reserve, $\rho=1$}
  \addplot[cGold, line width=1pt, dashed, mark=*, mark size=1.2pt, mark options={solid}] table[x=M,y=u090]{results/resilience.dat};
  \addlegendentry{$\rho=0.9$}
  \addplot[cInk, line width=1pt, mark=*, mark size=1.2pt] table[x=M,y=u080]{results/resilience.dat};
  \addlegendentry{$\rho=0.8$}
\nextgroupplot[xmin=1, xmax=15, ymin=0, ymax=1.05, xlabel={jurors per audit $J$}, ylabel={detection probability $\beta$},
  title={\scriptsize (b) juries and civic competence}, title style={yshift=-4pt}, legend pos=south east]
  \addplot[cInk, line width=1pt, domain=1:15, samples=15, mark=*, mark size=1.2pt] {1-(1-0.8)^x};
  \addlegendentry{$\bar e=0.8$}
  \addplot[cGold, line width=1pt, domain=1:15, samples=15, mark=*, mark size=1.2pt] {1-(1-0.4)^x};
  \addlegendentry{$\bar e=0.4$}
  \addplot[cGold, line width=1pt, dashed, domain=1:15, samples=15, mark=*, mark size=1.2pt, mark options={solid}] {1-(1-0.2)^x};
  \addlegendentry{$\bar e=0.2$}
  \draw[cMute, line width=0.6pt, densely dotted] (axis cs:1,0.95) -- (axis cs:15,0.95);
\nextgroupplot[xmin=0, xmax=2, ymin=0, ymax=1, grid=none,
  xlabel={care required per period, $h/H$}, ylabel={probability of need $\pi$},
  title={\scriptsize (c) needs that pooled care can meet}, title style={yshift=-4pt}]
  \addplot[name path=auto, cInk, line width=1pt, domain=0:2, samples=80] {1/(1+x)};
  \addplot[name path=labor, cGold, line width=1pt, domain=0:2, samples=80] {0.5/(0.5+x)};
  \addplot[cGold!30] fill between[of=auto and labor];
  \node[font=\scriptsize, anchor=west] at (axis cs:1.15,0.88) {not covered};
  \node[font=\scriptsize, anchor=west, text=cGold!55!black] (lbl) at (axis cs:0.75,0.70) {only automated};
  \draw[cGold!55!black, line width=0.4pt] (lbl.west) -- (axis cs:0.55,0.56);
  \node[font=\scriptsize, anchor=west] at (axis cs:0.05,0.12) {covered either way};
\end{groupplot}
\end{tikzpicture}
\caption{Mechanisms behind self-governance. (a) \Cref{prop:cover}(ii): probability that some load goes unserved in a period, against the number of cells, when each cell is down with probability \numFailRate{} percent and uses the share $\rho$ of its robot time. (b) \Cref{prop:oversight}(i): probability that a jury of $J$ persons drawn by lot detects a falsified record, for three levels of mean civic competence $\bar e$; the dotted line marks 95 percent. (c) \Cref{prop:cover}(iii) and (iv): as $m$ grows, pooled care covers a need of probability $\pi$ and size $h$ when $\pi<H/(H+h)$ (upper curve). With labor taking $w=H/2$ the frontier is the lower curve, and the shaded needs are covered only under automation.}
\label{fig:selfgov}
\end{figure}
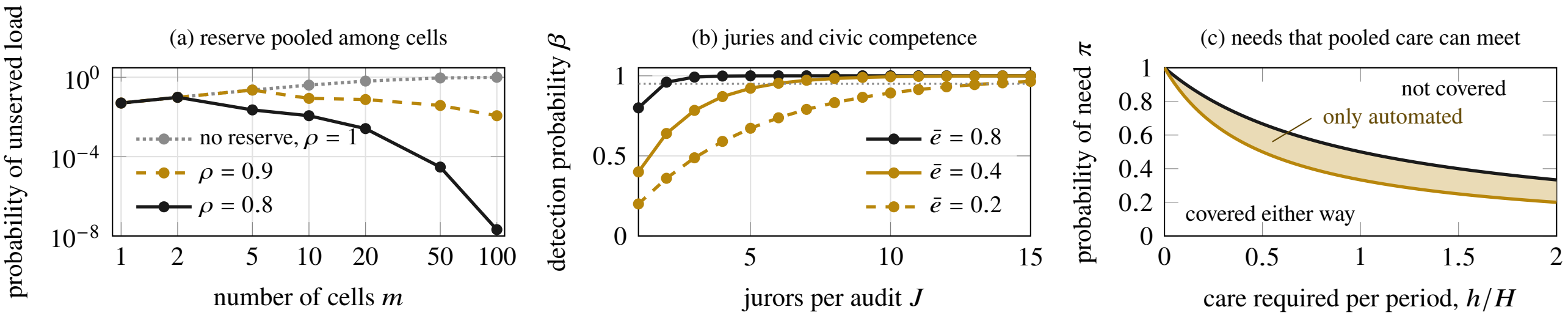

Part (ii) is the security of a federation of cells. One plant fails with probability $\pi$ whatever its size, and many cells without reserve fail more often than one, since some cell is then almost always down. With a reserve above the failure rate the order reverses and the probability of unserved load falls with the number of cells, as \Cref{fig:selfgov}(a) shows. Decentralization therefore buys security only together with a reserve, and replication supplies the reserve at the cost of its footprint. For $\ell=10$ and $\tau=1$, holding a fifth of robot time in reserve raises the charge for embodied robots by \numChargeEight{} percent. Security is paid for in sink capacity, which makes the size of the reserve a choice for persons under clause C5. Parts (iii) and (iv) apply the same arithmetic to care, and \Cref{fig:selfgov}(c) shows its reach. Whoever is uncertain of her own need gains from joining when care is worth more to the receiver than it costs the giver, and robots free the hours with which persons supply it. In a society of 30 members with $\pi=0.45$ and $h=8$ hours, needs go unmet in \numCareLabor{} percent of periods when labor takes 8 of 16 waking hours and in \numCareAuto{} percent when it takes none. When all $N$ persons form the pool and $\pi<\kappa$, part (i) bounds the probability of an unmet need for care by $\pi(1-\pi)/\big(N(\kappa-\pi)^2\big)$, which vanishes as $N$ grows. The contract needs enforcement and faces adverse selection, which we do not model. The goods that illness requires do not depend on it, since they belong to the dignity bundle of \Cref{as:pref}.

A charter binds a cell only if persons can check that it is kept. A steward whose records are false, by fault or by capture, is a failure beyond the sensing error $\delta$, and clause C5 meets it with juries. Let each record be audited at the end of its period by $J\ge1$ persons drawn by lot, independently and with replacement. Person $i$ notices a falsification, when there is one, with probability $e_i\in[0,1]$, independently of the others. We call $e_i$ her \emph{civic competence}: it combines the skill to read a record with the honesty to report what she reads, and $\bar e$ is its mean over persons.

\begin{proposition}[Oversight by juries]
\label{prop:oversight}
(i) A falsification is detected in a given period with probability $\beta=1-(1-\bar e)^J$, and if $\beta>0$ it lasts $1/\beta$ periods in expectation. (ii) For $0<\bar e<1$ and a target $\bar\beta\in(0,1)$, $\beta\ge\bar\beta$ if and only if $J\ge\ln(1-\bar\beta)/\ln(1-\bar e)$. (iii) Let a falsification yield $\gamma>0$ per period and forfeit $S\ge\gamma$ on detection. Its expected gain is at most zero if and only if $\beta\ge\gamma/S$, that is if and only if $\bar e\ge1-(1-\gamma/S)^{1/J}$.
\end{proposition}

\begin{proof}
(i) A juror drawn by lot misses a falsification with probability $\tfrac1N\sum_i(1-e_i)=1-\bar e$. Draws and observations are independent, so all $J$ jurors miss it with probability $(1-\bar e)^J$. Periods are independent, so the period of detection is geometric with mean $1/\beta$. (ii) The condition $(1-\bar e)^J\le1-\bar\beta$ is $J\ln(1-\bar e)\le\ln(1-\bar\beta)$, and $\ln(1-\bar e)<0$. (iii) The falsification collects $\gamma$ in each period up to detection and then forfeits $S$, so its expected gain is $\gamma/\beta-S$ if $\beta>0$ and is unbounded if $\beta=0$. The gain is at most zero exactly when $\beta\ge\gamma/S$, which is $(1-\bar e)^J\le1-\gamma/S$.
\end{proof}

Education enters the design here, as a requirement of verification, which is why the dignity bundle of \Cref{as:pref} contains it. \Cref{fig:selfgov}(b) draws part (i). At a mean competence of 0.2 a detection probability of 95 percent takes \numJurorsLow{} jurors per audit, and at 0.8 it takes \numJurorsHigh{}. By \Cref{prop:peace} the gain $\gamma$ is bounded by the value of the credits that a cell handles, so abundance lowers the competence that deterrence requires. The cells can measure $\bar e$ by planting $m$ known errors in their records and showing each to one juror. The share caught estimates $\bar e$ without bias, with variance $\bar e(1-\bar e)/m$, and a fall of the estimate signals that more capacity has to go to education. The model guarantees access to education, assumes that education raises competence, and leaves out collusion among jurors.

\section{Experiments}
\label{sec:experiments}

The results of \Cref{sec:theory} are exact, so the experiments check the implementation against closed forms, measure magnitudes that the theorems leave open, and compare the equal dividend with alternatives. They come in five tiers: closed-form checks, a synthetic federation, coordination without a center, resilience with oversight, and national emissions data. Every random configuration uses 25 seeds, and the code has \numTests{} tests, \numRefTests{} of which compare a routine with a reference.

\subsection{Closed-form checks}

The first tier checks the routines against six closed forms over 25 random instances each. The equilibrium of an economy with one good, one boundary and a common curvature is obtained by sorting the desires, and the existence condition of \Cref{thm:eq}(v) is set against a scan of the demand curve over a grid of prices. The stationary footprint of a robot stock is \eqref{eq:lifecycle}. The probability that pooled cover fails is binomial, for care and for cells, and the detection probability of a jury is that of \Cref{prop:oversight}(i); the three simulations run 20{,}000 periods or falsifications. The solvers agree with their references to machine precision, and the simulations differ from their laws by sampling error. The existence condition agrees with the price scan in all \numFrontierCases{} cases. In \numFrontierNone{} of them no price clears, and in \numFrontierNoneMixed{} of those some persons hold numéraire.

\subsection{Synthetic federation}

The second tier measures what the charter delivers between scarcity and abundance, and what changes when numéraire or the equal dividend is taken away. The economy has $N=2000$ persons in $M=20$ nodes, $n=8$ goods and $B=3$ boundaries, with $u_i(r)=\sum_g\mu_{ig}(d_{ig}r_g-r_g^2/2)$. Curvatures and footprints are uniform, on $[0.5,2]$ and $[0.1,1]$, and desires are log-normal with a common factor for each node. We divide all footprints by an \emph{ecological efficiency} $x$, holding $E$ fixed, scaled so that the economy is abundant exactly when $x\ge1$. Outcomes are the \emph{share of desires met}, the mean over goods of $r_{ig}/d_{ig}$, at equilibrium and at the floor, where each person consumes her best bundle in $F$ without trading. Panel A of \Cref{tab:synthetic} sweeps $x$ under \Cref{as:liq}. Its \emph{motive} column is the share of persons whose grievance exceeds a sanction worth \numMotive{} percent of the mean utility of a desired bundle. Rounds count the iterations of \Cref{thm:discovery} from $\lambda^0=0$ until the relative gap in $q$ is below $10^{-6}$ and no budget is exceeded by more than 0.1 percent. The last column is the mean overshoot of the budget, over all draws, when a charge fixed at the equilibrium price of the unshocked economy replaces the credits and desires receive a common log-normal shock of standard deviation 0.2. Panel B keeps the equal dividend at $x=0.5$ and removes the numéraire of part of the population. Panel C uses one boundary and varies who receives the issue above the dignity bundle.

\begin{table}[!ht]
\centering\small
\caption{Synthetic federation, 25 seeds (mean $\pm$ standard deviation). A \emph{binding} boundary has a positive price; worst-off is the lowest share of desires met; traded is the share of the issue of the tightest boundary used by others than its recipients. The \emph{surplus shortfall} is $W(E)$ minus the sum of utilities from goods, as a share of $W(E)$ minus that sum at the floor. Unaffordable envy is the share of persons who would prefer another's net trade and cannot pay for it.}
\label{tab:synthetic}
\footnotesize\setlength{\tabcolsep}{3.6pt}
\begin{tabular}{cccccccccc}
\toprule
\multicolumn{10}{l}{Panel A: efficiency sweep, ample numéraire, equal dividend}\\
$x$ & \shortstack{Binding\\boundaries} & \shortstack{Desires met,\\equilibrium} & \shortstack{Desires met,\\floor} & \shortstack{Worst-off,\\floor} & \shortstack{Worst-off,\\equilibrium} & \shortstack{Motive\\(\%)} & \shortstack{Traded\\(\%)} & \shortstack{Rounds\\median/max} & \shortstack{Charge\\overshoot (\%)}\\
\midrule
$0.25$ & $2.4$ & $0.16\pm0.02$ & $0.20\pm0.02$ & $0.02\pm0.01$ & $0.00\pm0.00$ & $100$ & $29.6$ & $535$/$2429$ & $18$ \\
$0.5$ & $2.0$ & $0.40\pm0.03$ & $0.44\pm0.02$ & $0.04\pm0.01$ & $0.09\pm0.03$ & $85$ & $18.8$ & $164$/$548$ & $13$ \\
$0.8$ & $1.2$ & $0.74\pm0.02$ & $0.75\pm0.02$ & $0.07\pm0.03$ & $0.46\pm0.05$ & $0$ & $12.7$ & $44$/$144$ & $9$ \\
$1$ & $0.0$ & $1.00\pm0.00$ & $0.88\pm0.01$ & $0.10\pm0.04$ & $1.00\pm0.00$ & $0$ & $10.1$ & $0$/$0$ & $7$ \\
$1.25$ & $0.0$ & $1.00\pm0.00$ & $0.96\pm0.01$ & $0.16\pm0.07$ & $1.00\pm0.00$ & $0$ & $2.5$ & $0$/$0$ & $1$ \\
\bottomrule
\end{tabular}

\vspace{3pt}
\begin{tabular}{lcccc}
\toprule
\multicolumn{5}{l}{Panel B: persons without numéraire, $x=0.5$, three boundaries, equal dividend}\\
Persons without numéraire & Surplus shortfall (\%) & Relative value of the issue & Unaffordable envy (\%) & Desires met\\
\midrule
25\%, at random & $13\pm3$ & $0.92\pm0.01$ & $4$ & $0.40\pm0.03$ \\
50\%, at random & $25\pm5$ & $0.82\pm0.02$ & $10$ & $0.41\pm0.03$ \\
75\%, at random & $41\pm8$ & $0.68\pm0.02$ & $16$ & $0.43\pm0.03$ \\
25\%, largest buyers & $51\pm9$ & $0.70\pm0.02$ & $20$ & $0.43\pm0.02$ \\
25\%, largest sellers & $0\pm0$ & $1.00\pm0.00$ & $0$ & $0.40\pm0.03$ \\
\bottomrule
\end{tabular}

\vspace{3pt}
\begin{tabular}{lccccc}
\toprule
\multicolumn{6}{l}{Panel C: who receives the issue, $x=0.5$, one boundary}\\
Recipients & \shortstack{Without\\numéraire} & \shortstack{Guaranteed share\\(of $E/N$)} & Desires met & Worst-off & No goods (\%)\\
\midrule
Equal dividend & $0\%$ & $1.00$ & $0.42\pm0.05$ & $0.13\pm0.06$ & $0$ \\
Proportional to desire & $0\%$ & $0.43$ & $0.42\pm0.05$ & $0.13\pm0.06$ & $0$ \\
Owners: 10\% of persons & $0\%$ & $0.00$ & $0.42\pm0.05$ & $0.13\pm0.06$ & $0$ \\
Equal dividend & $50\%$ & $1.00$ & $0.44\pm0.05$ & $0.05\pm0.01$ & $0$ \\
Proportional to desire & $50\%$ & $0.43$ & $0.43\pm0.05$ & $0.13\pm0.05$ & $0$ \\
Owners: 10\% of persons & $50\%$ & $0.00$ & $0.49\pm0.01$ & $0.00\pm0.00$ & $45$ \\
\bottomrule
\end{tabular}
\end{table}

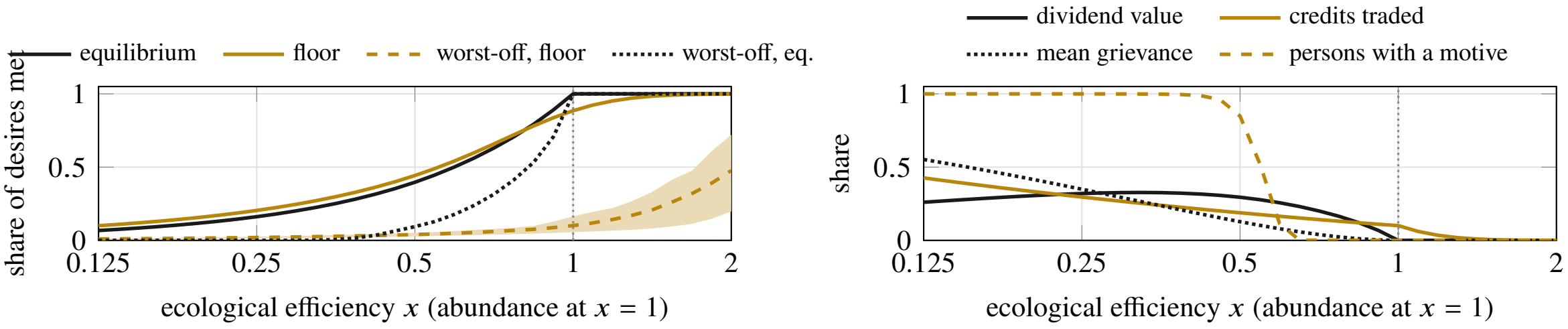
\begin{figure}[!ht]
\centering
\begin{tikzpicture}
\begin{groupplot}[group style={group size=2 by 1, horizontal sep=1.9cm},
  width=0.45\textwidth, height=3.1cm, xmode=log, xmin=0.125, xmax=2,
  xtick={0.125,0.25,0.5,1,2}, xticklabels={0.125,0.25,0.5,1,2},
  xlabel={ecological efficiency $x$ (abundance at $x=1$)},
  label style={font=\footnotesize}, tick label style={font=\footnotesize},
  legend style={font=\scriptsize, draw=none, fill=none, legend cell align=left, at={(0.5,1.04)}, anchor=south, legend columns=4, /tikz/every even column/.append style={column sep=5pt}},
  grid=major, grid style={cMute!25}]
\nextgroupplot[ylabel={share of desires met}, ymin=0, ymax=1.05]
  \addplot[name path=wlo, draw=none, forget plot] table[x=x,y=worst_fl_lo]{results/regime.dat};
  \addplot[name path=whi, draw=none, forget plot] table[x=x,y=worst_fl_hi]{results/regime.dat};
  \addplot[cGold!30, forget plot] fill between[of=wlo and whi];
  \addplot[cInk, line width=1pt] table[x=x,y=q_eq_mean]{results/regime.dat};
  \addlegendentry{equilibrium}
  \addplot[cGold, line width=1pt] table[x=x,y=q_fl_mean]{results/regime.dat};
  \addlegendentry{floor}
  \addplot[cGold, line width=1pt, dashed] table[x=x,y=worst_fl_mean]{results/regime.dat};
  \addlegendentry{worst-off, floor}
  \addplot[cInk, line width=1pt, densely dotted] table[x=x,y=worst_eq_mean]{results/regime.dat};
  \addlegendentry{worst-off, eq.}
  \draw[cMute, line width=0.6pt, densely dotted] (axis cs:1,0) -- (axis cs:1,1.05);
\nextgroupplot[ylabel={share}, ymin=0, ymax=1.05, legend style={legend columns=2}]
  \addplot[cInk, line width=1pt] table[x=x,y=income_mean]{results/regime.dat};
  \addlegendentry{dividend value}
  \addplot[cGold, line width=1pt] table[x=x,y=traded_mean]{results/regime.dat};
  \addlegendentry{credits traded}
  \addplot[cInk, line width=1pt, densely dotted] table[x=x,y=griev_mean]{results/regime.dat};
  \addlegendentry{mean grievance}
  \addplot[cGold, line width=1pt, dashed] table[x=x,y=motive_mean]{results/regime.dat};
  \addlegendentry{persons with a motive}
  \draw[cMute, line width=0.6pt, densely dotted] (axis cs:1,0) -- (axis cs:1,1.05);
\end{groupplot}
\end{tikzpicture}
\caption{Regimes of the synthetic federation against ecological efficiency (means over 25 seeds; the band spans the 10th to 90th percentile of the worst-off share at the floor). Left: share of desires met. Right: value of a person's dividend and mean grievance, both relative to the mean utility of a desired bundle. The other two curves are the share of the issue used by persons other than its recipients and the share of persons with a motive for conflict as in Panel A. The dotted line marks the abundance threshold.}
\label{fig:regime}
\end{figure}

Panel A and \Cref{fig:regime} show the path to abundance. From $x=1$ every price is zero and every person consumes her desired bundle. Below it the floor is modest: at $x=0.25$ it meets \numFloorMeanLow{} percent of desires on average and \numFloorWorstLow{} percent for the worst-off person, whose desires are large relative to an equal dividend. Exchange does not raise the average share of desires met. It moves credits to the persons who value them most, \numTradedLow{} percent of the issue at $x=0.25$, and pays the sellers in numéraire; \numNothingLow{} percent of persons then sell their whole dividend above the dignity bundle. Coordination from free credits takes a median of \numRoundsLowMedian{} rounds at $x=0.25$ and at most \numRoundsLowMax{}, with the gap never above \numRatioMax{} of the bound in \eqref{eq:rate}. A fixed charge exceeds the budget in \numChargeOverShareHalf{} percent of draws at $x=0.5$, by \numChargeOverMeanHalf{} percent on average over all draws, and the credits never do.

The motive for conflict follows scarcity, as \Cref{prop:peace} states. At $x=0.25$ the mean grievance is \numGrievLow{} percent of the mean utility of a desired bundle, and \numMotiveLow{} percent of persons would gain more than the sanction by taking goods. At $x=0.5$ the two figures are \numGrievHalf{} and \numMotiveHalf{} percent, at $x=0.8$ they are \numGrievEight{} and \numMotiveEight{} percent, and from $x=1$ both are zero. Security is dearest where the floor is lowest.

Without numéraire for half of the population at random, \numShortHalf{} percent of the attainable gain in surplus is forgone and \numEnviousHalf{} percent of persons would prefer a trade that they cannot pay for. Who lacks numéraire matters more than how many: the shortfall is \numShortBuyers{} percent when the quarter without numéraire are those who would buy most, and \numShortSellers{} percent when they are those who would sell most. Panel C varies who receives the issue; with ample numéraire the allocation of goods is the same under every division, as \Cref{thm:eq}(iv) states. In its third row a tenth of the persons receive the whole issue. Without numéraire for half of the population, that economy leaves with no goods above the dignity bundle the \numConcNothing{} percent who hold neither share nor numéraire, and the equal dividend leaves none. Shares in proportion to desire treat the worst-off person better, presuppose that desires are known, and guarantee less than half of the equal share.

\subsection{Coordination without a center}

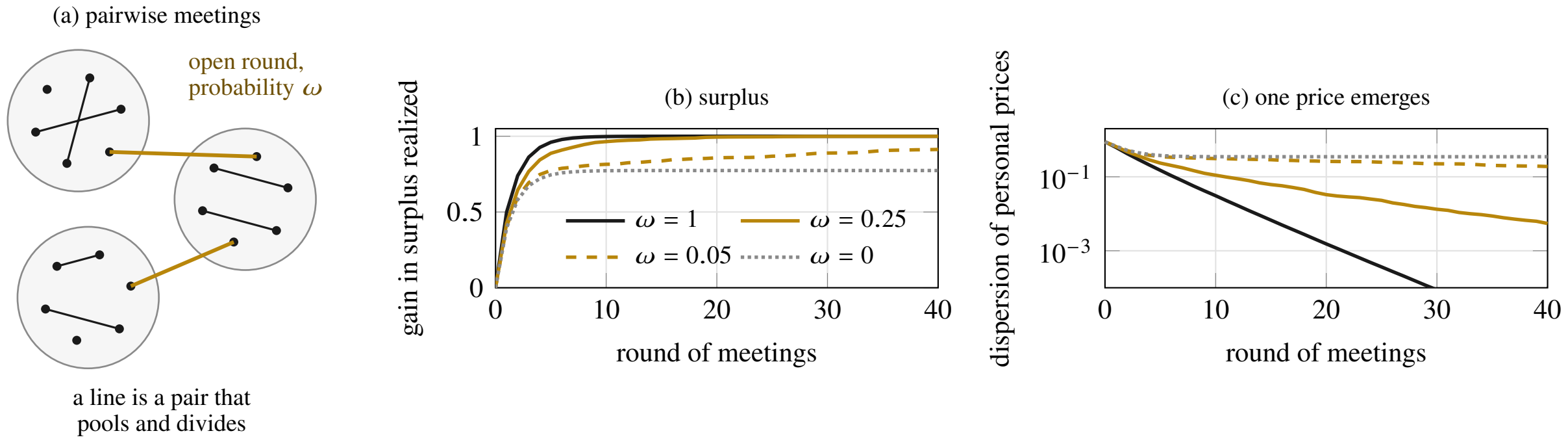
\begin{figure}[!ht]
\centering
\begin{tikzpicture}
\begin{scope}[>=Stealth, font=\scriptsize, shift={(-5.0cm,-0.8cm)}]
  \node[font=\scriptsize] at (1.55,3.55) {(a) pairwise meetings};
  \foreach \cx/\cy/\nm in {0.75/2.5/A, 2.45/1.7/B, 0.85/0.7/C} {
    \draw[cMute, line width=0.5pt, fill=cMute!8] (\cx,\cy) circle (0.72);
    \foreach \k in {0,...,5} { \fill[cInk] ($(\cx,\cy)+(60*\k+15:0.45)$) circle (1.3pt) coordinate (\nm\k); }
  }
  \draw[cInk, line width=0.6pt] (A0) -- (A3) (A1) -- (A4) (B0) -- (B2) (B3) -- (B5) (C1) -- (C2) (C3) -- (C5);
  \draw[cGold, line width=1.1pt] (A5) -- (B1);
  \draw[cGold, line width=1.1pt] (C0) -- (B4);
  \node[anchor=west, text=cGold!60!black, align=left] at (1.75,2.95) {open round,\\ probability $\omega$};
  \node[anchor=north, align=center] at (1.6,-0.1) {a line is a pair that\\ pools and divides};
\end{scope}
\begin{groupplot}[group style={group size=2 by 1, horizontal sep=1.7cm},
  width=0.35\textwidth, height=3.2cm, xmin=0, xmax=40, xlabel={round of meetings},
  label style={font=\footnotesize}, tick label style={font=\footnotesize},
  legend style={font=\scriptsize, draw=none, fill=none, legend cell align=left},
  grid=major, grid style={cMute!25}]
\nextgroupplot[ylabel={gain in surplus realized}, ymin=0, ymax=1.05, title={\scriptsize (b) surplus}, title style={yshift=-4pt}, legend pos=south east, legend columns=2]
  \addplot[cInk, line width=1pt] table[x=round,y=cap_o100]{results/process.dat};
  \addlegendentry{$\omega=1$}
  \addplot[cGold, line width=1pt] table[x=round,y=cap_o025]{results/process.dat};
  \addlegendentry{$\omega=0.25$}
  \addplot[cGold, line width=1pt, dashed] table[x=round,y=cap_o005]{results/process.dat};
  \addlegendentry{$\omega=0.05$}
  \addplot[cMute, line width=1pt, densely dotted] table[x=round,y=cap_o000]{results/process.dat};
  \addlegendentry{$\omega=0$}
\nextgroupplot[ylabel={dispersion of personal prices}, ymode=log, ymin=1e-4, ymax=2, title={\scriptsize (c) one price emerges}, title style={yshift=-4pt}]
  \addplot[cInk, line width=1pt] table[x=round,y=disp_o100]{results/process.dat};
  \addplot[cGold, line width=1pt] table[x=round,y=disp_o025]{results/process.dat};
  \addplot[cGold, line width=1pt, dashed] table[x=round,y=disp_o005]{results/process.dat};
  \addplot[cMute, line width=1pt, densely dotted] table[x=round,y=disp_o000]{results/process.dat};
\end{groupplot}
\end{tikzpicture}
\caption{Coordination without a center (means over 25 seeds, $x=0.5$). (a) Agents meet in pairs inside their node, and across nodes in open rounds. (b) Share of the gain in surplus realized after each round, for four values of the openness $\omega$. (c) Dispersion of personal prices, same line styles, on a logarithmic scale; it vanishes when a single price has emerged.}
\label{fig:process}
\end{figure}

\Cref{thm:discovery} supposes that a common price is posted. The third tier removes that supposition and asks whether settlement between pairs reaches the same allocation. Each person's agent starts at the floor. In every round agents meet in random pairs, as \Cref{fig:process}(a) sketches; a pair pools its credits, divides them efficiently, and the member who ends with more pays the other in numéraire at the pair's own prices. With probability $\omega$ the round is open and any two agents can meet; otherwise only residents of the same node meet. No price leaves the pair. Under \Cref{as:liq} we run 40 rounds at $x=0.5$ for four values of the \emph{openness} $\omega$. We record the share of the gain in surplus realized and the dispersion of personal prices, the coefficient of variation of the value that each person's latest prices assign to the budget.

\Cref{fig:process} shows that the federation needs no posted price. With unrestricted meetings, \numProcOpenFive{} percent of the gain is realized after five rounds and \numProcOpenTen{} percent after ten, and personal prices converge to one. No person ends below her floor. Settlement confined to nodes stops at \numProcClosed{} percent, because the rest of the gain lies between nodes whose residents desire different things. An open round in one out of four recovers \numProcQuarterTwenty{} percent within twenty rounds. Efficiency needs open settlement between cells, and the floor needs none.

\subsection{Resilience and oversight}

The fourth tier evaluates the closed forms of \Cref{prop:cover}(ii) and \Cref{prop:oversight}, drawn in \Cref{fig:selfgov}(a) and (b). Each cell is down with probability \numFailRate{} percent per period, $\ell=10$ and $\tau=1$. The reserve is priced by the rise of the charge for embodied robots and by the efficiency at which abundance begins when embodied robots are \numRobotShare{} percent of every footprint at full use. The computation separates decentralization from reserve. Without reserve, twenty cells leave some load unserved in \numOutTwentyFull{} percent of periods, where a single plant fails in \numOutOne{} percent. With a tenth of robot time in reserve the figure for twenty cells is \numOutTwentyNine{} percent, and with a fifth it is \numOutTwentyEight{} percent. The fifth in reserve raises the charge for embodied robots by \numChargeEight{} percent and moves the abundance threshold from $x=1$ to $x=\numThresholdEight$. Three jurors detect a falsification with probability \numDetLowThree{} percent at a mean competence of 0.2 and \numDetHighThree{} percent at 0.8, and the falsification lasts \numEpisodeLow{} periods on average in the first case. For a detection probability of 95 percent the jury shrinks from \numJurorsLow{} persons to \numJurorsHigh{} between the lowest and the highest competence of the panel.

\subsection{National emissions}

The last tier applies the equal dividend to real footprints of the one sink with good country-level data, using territorial emissions of carbon dioxide from fossil fuels and industry in 2023 for \numCountries{} countries and territories \citep{ritchie2023co2}. The mean is \numWorldMean{} tonnes per person; countries stand for their average resident, and the annual budget is taken as given at three shares of 2023 emissions. \Cref{tab:emissions} compares the equal dividend with grandfathered shares, which follow each country's current emissions, for the half of mankind that lives in the lowest-emitting countries, whose current mean is \numLowCurrent{} tonnes.

\begin{table}[!ht]
\centering\small
\caption{Equal dividend and grandfathered shares under a cap on carbon dioxide, by country, 2023. Population covered lives in countries whose emissions per person fit within the equal dividend; the last two columns give the mean share of the lower-emitting half of mankind.}
\label{tab:emissions}
\begin{tabular}{ccccc}
\toprule
Cap (share of 2023) & Dividend (t per person) & Population covered (\%) & Grandfathered (t) & Equal dividend (t)\\
\midrule
$100\%$ & $4.58$ & $64$ & $1.33$ & $4.58$ \\
$50\%$ & $2.29$ & $47$ & $0.66$ & $2.29$ \\
$25\%$ & $1.15$ & $23$ & $0.33$ & $1.15$ \\
\bottomrule
\end{tabular}
\end{table}

A cap at current emissions with an equal dividend would cover the present footprint of \numCoveredFull{} percent of mankind. A cap at half of it would cover \numCoveredHalf{} percent, and would give the lower-emitting half \numAllowHalf{} tonnes per person, where grandfathering gives it \numLowGfHalf{} on average and guarantees no more than \numMinGfHalf{} to everyone. If every country abated in the same proportion, \numSellers{} percent of mankind would be net sellers of credits and \numSold{} percent of the issue would change hands at any level of the cap. The exercise concerns one sink and uses no model of demand, and \Cref{sec:conclusion} draws the consequences of the five tiers.

\section{Conclusion}
\label{sec:conclusion}

This section states what was done, what was found, what it means and what limits it, and ends with future work. We designed an institution for an economy in which robots replicate and labor is not an input to production, built on cells without owner that follow a public charter of five clauses.

A cell that delivers at cost sustains itself, and the dividend makes a floor affordable at every price whether or not a person works. What illness or disability requires is covered in full, and all persons share its cost in equal parts. Every equilibrium is Pareto efficient, scarcity ends exactly when all desired bundles fit within the budget, and the motive for conflict over goods vanishes with scarcity. Cells find prices from footprint totals alone, and settlement in pairs reaches the same allocation if nodes are open to one another. Pooled reserve keeps service through failures at a stated ecological price and covers care, and juries detect falsified records at a rate set by civic competence. When some persons hold no numéraire the price of credits can fail to exist, and \numShortQuarter{} to \numShortThreeQ{} percent of the gain that exchange adds to the floor was forgone in the synthetic federation.

Under the single premise that needs come first and the rest of their net product is owed to all persons equally, machines that govern themselves under such a charter leave no one without goods. The guarantees depend on one another: abundance lowers the security that peace requires, reserve turns many cells into safety, and education turns public records into truth that persons can check. The scarce goods are then human time, where care and work live, and nature, which the limit protects.

The equal claim is an axiom, open designs leave the incentive to create them unexplained, and abundance rests on satiable wants for a fixed set of goods. Needs are taken as certified, births dilute every dividend, and the effect of education on competence and honesty is assumed. Stewards are assumed to execute the charter, and collusion among jurors and the procedure that sets the budget are not analysed. The results are stationary, at zero interest, and silent on the transition, on stocks such as atmospheric carbon, and on land, ore and transport. Future work follows these limits. The first task is to replace the fixed rule of the stewards with learning agents, with the audit of \Cref{prop:oversight} as the test of whether they keep the charter. Further tasks are a dynamic model with interest, a growing robot stock and sinks as stocks, and a theory of the economy without ample numéraire in several boundaries. The last are the certification of needs, the design of the deliberation that sets the budget and the reserve, and a calibration of the floor for several sinks.

\bibliographystyle{abbrvnat-compact}
\begingroup\linespread{0.94}\footnotesize\setlength{\columnsep}{14pt}\setlength{\multicolsep}{4pt plus 2pt minus 1pt}
\renewcommand{\bibsection}{}
\begin{multicols}{2}[\section*{References}]
\bibliography{references}
\end{multicols}
\endgroup

\end{document}